\documentclass[aps, prl, reprint, amsmath, July, superscriptaddress]{revtex4-2}

\usepackage{graphicx}
\usepackage{dcolumn}
\usepackage{bm}

\begin{document}

\preprint{APS/123-QED}

\title{\textbf{Microscopic Origin of Thermodynamic and Transport Crossovers in Supercritical Fluids}}

\author{Zhenhao Yu}
\affiliation{Zhejiang Key Laboratory of Micro-Nano Quantum Chips and Quantum Control, School of Physics, Zhejiang University, Hangzhou 310058, China}
\author{Bing Yang}
\affiliation{Zhejiang Key Laboratory of Micro-Nano Quantum Chips and Quantum Control, School of Physics, Zhejiang University, Hangzhou 310058, China}
\author{Junhao Chen}
\affiliation{Zhejiang Key Laboratory of Micro-Nano Quantum Chips and Quantum Control, School of Physics, Zhejiang University, Hangzhou 310058, China}
\author{Rui Yang}
\affiliation{Zhejiang Key Laboratory of Micro-Nano Quantum Chips and Quantum Control, School of Physics, Zhejiang University, Hangzhou 310058, China}
\author{Yakun Zeng}
\affiliation{Zhejiang Key Laboratory of Micro-Nano Quantum Chips and Quantum Control, School of Physics, Zhejiang University, Hangzhou 310058, China}
\author{Tonghui Li}
\affiliation{Zhejiang Key Laboratory of Micro-Nano Quantum Chips and Quantum Control, School of Physics, Zhejiang University, Hangzhou 310058, China}
\author{Boxu Jiang}
\affiliation{Zhejiang Key Laboratory of Micro-Nano Quantum Chips and Quantum Control, School of Physics, Zhejiang University, Hangzhou 310058, China}
\author{Yike Tian}
\affiliation{Zhejiang Key Laboratory of Micro-Nano Quantum Chips and Quantum Control, School of Physics, Zhejiang University, Hangzhou 310058, China}
\author{Yinqiao Wang}
\affiliation{Institute for Advanced Study in Physics and School of Physics, Zhejiang University, Hangzhou 310058, China}
\author{Hao Hu}
\affiliation{School of Physics, Anhui University, Hefei 230601, China}
\author{Maoxin Liu}
\affiliation{School of Systems Science and Institute of Nonequilibrium Systems, Beijing Normal University, Beijing 100875, China}
\author{Xiaosong Chen}
\affiliation{Institute for Advanced Study in Physics and School of Physics, Zhejiang University, Hangzhou 310058, China}
\author{Rui Shi}
\email{ruishi@zju.edu.cn}
\affiliation{Zhejiang Key Laboratory of Micro-Nano Quantum Chips and Quantum Control, School of Physics, Zhejiang University, Hangzhou 310058, China}

\date{\today}

\begin{abstract}
Supercritical fluids (SCFs) continuously interpolate between gas-like and liquid-like behavior, yet the microscopic origin of their transport crossover remains unresolved. Combining molecular dynamics simulations, theoretical modeling, and analysis of experimental data, we show that macroscopic transport emerges from population-weighted competition between activated barrier crossing in liquid-like local environments and barrierless collisions in gas-like environments. A two-state thermodynamic model determines the fraction of liquid-like local environments, $s(T,P)$, which controls viscosity and diffusion through a population-weighted transport model. This framework provides a unified quantitative description of thermodynamic and transport behavior in water, argon, and carbon dioxide and explains the experimentally observed Lorentzian--Gaussian crossover of the dynamic structure factor. 
Remarkably, the peak dynamic response scales with the 3D Ising susceptibility exponent $\gamma=1.24$, directly linking transport crossovers to critical thermodynamic fluctuations. These findings reveal the thermal redistribution of local populations as the organizing principle that couples critical thermodynamics to macroscopic transport in SCFs.
\end{abstract}

\maketitle


\textit{Introduction---}Above the liquid--gas critical point, a fluid no longer separates into liquid and vapor. The absence of a phase boundary, however, does not make the supercritical state thermodynamically or dynamically featureless. A supercritical fluid can interpolate between liquid-like and gas-like behavior while remaining macroscopically homogeneous. This coexistence of thermodynamic continuity and transport reorganization is a central peculiarity of supercritical matter.

This peculiarity raises a fundamental statistical-physics question: if no first-order boundary is crossed, what microscopic variable organizes the crossover between liquid-like and gas-like transport? The thermodynamic side of this problem is comparatively well understood. The van der Waals equation of state unified the liquid--gas transition and the supercritical regime~\cite{vanderWaals1873}, and Lee and Yang connected the liquid--gas critical point to the Ising universality class through the lattice-gas model~\cite{yang1952statistical,lee1952statistical}. Modern equations of state and scaling descriptions accurately capture equilibrium properties and thermodynamic response maxima, such as those of $C_P$ and $\kappa_T$, whose supercritical loci are commonly referred to as Widom lines~\cite{simeoni2010,gallo2014,li2024thermodynamic,ouyang2024}. Yet these thermodynamic descriptions do not explain how transport crosses over between liquid-like and gas-like character across the same region.

Existing theories of supercritical transport have largely followed two routes. One extends dilute-gas kinetic theory through empirical density and temperature expansions~\cite{rowley1997diffusion,woodcock2006equation}, whereas the other adds critical enhancements to an empirical noncritical transport background~\cite{watson1980,huber2009,fenghour1998viscosity}. These approaches can be quantitatively useful, but they do not identify the microscopic mechanism underlying liquid-like transport on one side of the crossover and gas-like transport on the other. In this sense, the crossover is described but not explained: accurate interpolation formulas exist without a microscopic physical mechanism.

Recent scattering experiments have made this deficiency more acute. Inelastic X-ray scattering reveals coexisting liquid-like and gas-like kinetic modes in supercritical water~\cite{sun2020}, while quasi-elastic neutron scattering shows a crossover between Lorentzian and Gaussian line shapes of the dynamic structure factor in supercritical methane~\cite{ranieri2024}. These observations demonstrate that supercritical transport carries both liquid-like and gas-like dynamical signatures, but the microscopic origin of the transport crossover and its connection to supercritical thermodynamics remain unresolved.

Here we identify activated barrier crossing in liquid-like local environments and barrierless collisions in gas-like environments as the two elementary transport mechanisms in SCFs. We couple a two-state thermodynamic model to a population-weighted transport model through the fraction of liquid-like local environments, $s(T,P)$. The framework provides a unified quantitative description of thermodynamic and transport behavior in water, argon, and carbon dioxide. Remarkably, the peak dynamic response scales with the 3D Ising susceptibility exponent $\gamma=1.24$, directly linking transport crossovers to critical thermodynamic fluctuations. Together, these results identify the thermal redistribution of local populations as the common organizing principle for thermodynamic and transport crossovers in supercritical fluids.

\begin{figure}[t!]
	\centering
	\includegraphics[width=\columnwidth]{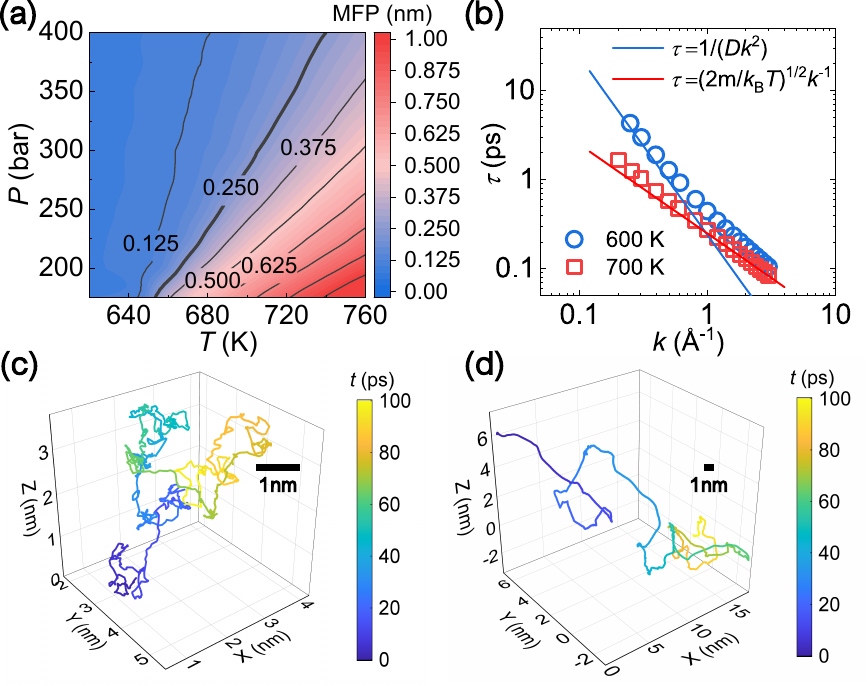} 
	\caption{\label{fig:1}
	Microscopic kinetic crossover in supercritical water.
	(a) Mean free path (MFP) of TIP4P/2005 water in the $T$--$P$ plane. The crossover between liquid-like and gas-like kinetics is identified by $\mathrm{MFP}=a$, where $a=0.23$ nm is the molecular length scale determined from the oxygen--oxygen radial distribution function.
	(b) Wave-vector-dependent structural relaxation time $\tau(k)$ at 175 bar in the liquid-like state (600 K; circles) and gas-like state (700 K; squares). The liquid-like state exhibits the diffusive scaling $\tau \propto k^{-2}$, whereas the gas-like state exhibits the ballistic scaling $\tau \propto k^{-1}$.
	(c),(d) Representative single-molecule trajectories in the liquid-like [(c), 600 K] and gas-like [(d), 700 K] states at 175 bar. The scale bar is 1 nm.
	}
\end{figure}

\textit{Kinetic mechanism---}To identify the microscopic transport mechanisms, we performed molecular dynamics simulations of TIP4P/2005 water at 400 state points spanning 600--800 K and 175--400 bar, covering the supercritical and near-critical regimes of the model (see Supplemental Material).
Figure~\ref{fig:1}(a) shows the mean free path (MFP), $\lambda$, extracted from the short-time ballistic regime of the mean-squared displacement (MSD) following Ref.~\cite{rizk2022}. In dilute gases, the MFP exceeds the molecular length scale, and transport is dominated by barrierless molecular collisions. In dense liquids, an analogous effective MFP can still be defined from the short-time MSD~\cite{rizk2022}; this length is shorter than the molecular length scale, signaling a dense, caged regime in which transport is controlled by thermally activated crossing of transient barriers generated by the surrounding molecular environment. We quantify this kinetic crossover using the dimensionless Knudsen number, $\mathrm{Kn}=\lambda/a$, where $\lambda$ is the effective dynamical MFP and $a\simeq0.23$~nm is the molecular length scale defined from the oxygen--oxygen radial distribution function (Fig.~S1). Thus, supercritical water crosses continuously between these limits: liquid-like for $\mathrm{Kn}<1$ and gas-like for $\mathrm{Kn}>1$.

The same crossover appears in the self-intermediate scattering function $F_s(k,t)$. In the liquid-like state (175 bar, 600 K), $\tau(k)=D^{-1}k^{-2}$ and $F_s(k,t)$ decays exponentially in time at small $k$, as expected for diffusion. In the gas-like state (175 bar, 700 K), $\tau(k)=(2m/k_\mathrm{B}T)^{1/2}k^{-1}$ and $F_s(k,t)$ decays as a Gaussian in time at large $k$, as expected for ballistic motion (Fig.~S2). Representative single-molecule trajectories visualize the contrast between activation-dominated and collision-dominated motion [Figs.~\ref{fig:1}(c) and \ref{fig:1}(d)]. The corresponding Lorentzian and Gaussian line shapes of the frequency-domain dynamic structure factor are consistent with recent quasi-elastic neutron scattering measurements~\cite{ranieri2024}.

\textit{Two-state thermodynamic model---}SCFs exhibit transient molecular clustering and heterogeneous local density fluctuations~\cite{bernabei2008percolation,ha2019universality,simeski2023supercritical,majumdar2024direct,Yang2026Eigen}. Their local density distributions have been interpreted as dispersed gas-like and dense liquid-like environments~\cite{yoon2017monte,yoon2019corresponding,ha2019universality}, analogous to vacant and occupied lattice-gas states~\cite{lee1952statistical} and to low- and high-density environments in the supercritical regime of the liquid--liquid transition in water~\cite{shi2020anomalies,debenedetti2020second,yu2023unified,you2026experimental}. We therefore describe an SCF as a nonideal mixture of liquid-like and gas-like local environments with reduced Gibbs free energy~\cite{russo2014understanding,singh2016two,shi2018common,caupin2019thermodynamics,shi2020anomalies,yu2023unified}
\begin{equation}
	\label{eq:G}
	\hat{G}(T,P)=\hat{G}_g+s\Delta\hat{G}
	+\hat{T}[s\ln s+(1-s)\ln(1-s)]
	+\hat{J}s(1-s),
\end{equation}
where $s$ is the fraction of liquid-like local environments, $\Delta\hat{G}=\hat{G}_l-\hat{G}_g$, $\hat{G}_l$ and $\hat{G}_g$ are the reduced Gibbs free energies of the liquid-like and gas-like states, respectively, $\hat{J}=J/(k_\mathrm{B}T_c)$, $\hat{T}=T/T_c$, and $\hat{G}=G/(k_\mathrm{B}T_c)$. Minimizing $\hat G$ with respect to $s$ gives the equilibrium $s(T,P)$; thermodynamic observables follow from derivatives of the equilibrium free energy (see Supplemental Material).

\begin{figure}[t!]
	\centering
	\includegraphics[width=\columnwidth]{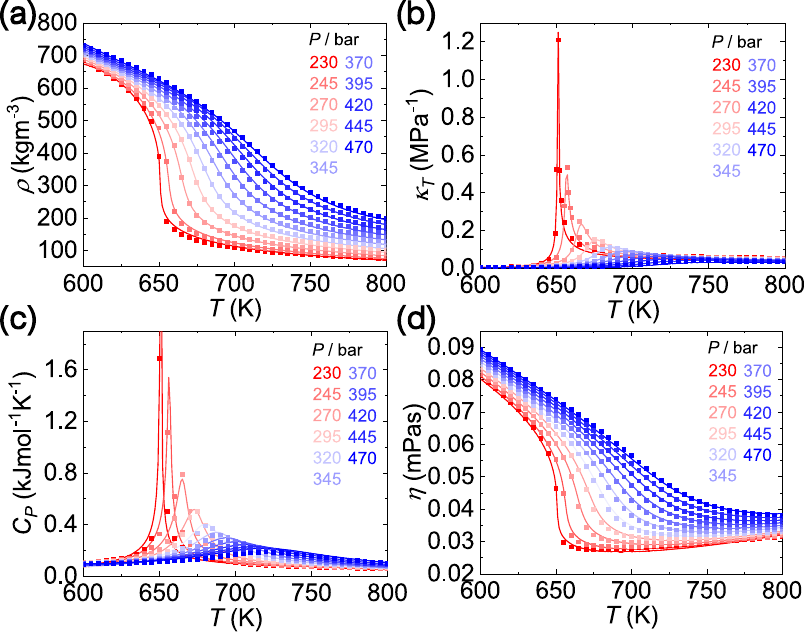}
	\caption{\label{fig:2}
	Unified description of thermodynamic and transport properties of supercritical water.
	Temperature dependence of the density $\rho$ (a), isothermal compressibility $\kappa_T$ (b), isobaric heat capacity $C_P$ (c), and viscosity $\eta$ (d) along representative isobars. Symbols denote reference data from the NIST database~\cite{Lemmon2026NIST,wagnerIAPWSFormulation19952002a}; solid lines are fits obtained from the two-state thermodynamic model combined with the annealed two-state transport model through the shared liquid-like fraction $s$.
	}
\end{figure}

\textit{Annealed two-state transport model---}We describe a transport quantity $X$, representing either $\eta$ or $1/D$, using the two limiting mechanisms identified above. In liquid-like environments, transport is controlled by thermally activated crossing of transient barriers generated by the surrounding molecular environment, motivating an Arrhenius-type contribution,
\begin{equation}
	X_l=X_0\left(\frac{T}{T_c}\right)^{\lambda_l}
	\exp\left(\frac{E_\mathrm{a}}{k_\mathrm{B}T}\right),
	\label{eq:Xl}
\end{equation}
where $E_\mathrm{a}$ is the activation barrier and $\lambda_l$ is an algebraic exponent chosen so that the liquid-state limit is consistent with the Stokes--Einstein relation ($\lambda_l=0$ for $1/D$ and $\lambda_l=1$ for $\eta$)~\cite{shi2020anomalies}. In gas-like environments, by contrast, transport is dominated by barrierless molecular collisions, giving a collision-dominated contribution,
\begin{equation}
	X_g=X_0\left(\frac{T}{T_c}\right)^{\lambda_g}
	\left(\frac{P}{P_c}\right)^\mu
	\exp\left(\frac{E_\mathrm{a}^g}{k_\mathrm{B}T}\right),
	\label{eq:Xg}
\end{equation}
where $E_\mathrm{a}^g\simeq0$ represents the barrierless gas-like limit, and the algebraic dependence on $T$ and $P$ accounts for the kinetic scaling of collision-dominated transport.

We treat the transient local environments within an annealed approximation~\cite{ranieri2024,majumdar2024direct}, assuming that long-time transport samples the equilibrium populations determined by the two-state thermodynamic model. This gives (see Supplemental Material)
\begin{equation}
	\label{eq:X}
	X=X_0
	\left(\frac{P}{P_c}\right)^{\mu(1-s)}
	\left(\frac{T}{T_c}\right)^{\lambda_g(1-s)+\lambda_l s}
	\exp\left(\frac{sE_\mathrm{a}}{k_\mathrm{B}T}\right).
\end{equation}
In this representation, the effective activation barrier controlling transport is not a fixed material parameter, but an annealed, population-weighted barrier set by the thermodynamic fraction $s$, $E_\mathrm{ann}=sE_\mathrm{a}+(1-s)E_\mathrm{a}^g\simeq sE_\mathrm{a}$. Because $s(T,P)$ is determined by the thermodynamic model, Eq.~(\ref{eq:X}) directly couples macroscopic transport to supercritical thermodynamics.

Figure~\ref{fig:2} shows that the framework quantitatively describes NIST reference data~\cite{Lemmon2026NIST,wagnerIAPWSFormulation19952002a} for the density $\rho$, isothermal compressibility $\kappa_T$, isobaric heat capacity $C_P$, and viscosity $\eta$ of supercritical water. It also describes argon, carbon dioxide, and simulated TIP4P/2005 water over broad temperature and pressure ranges (Figs.~S3--S5), demonstrating the robustness of the framework across fluids with distinct intermolecular interactions.

\begin{figure}[t!]
	\centering
	\includegraphics[width=\columnwidth]{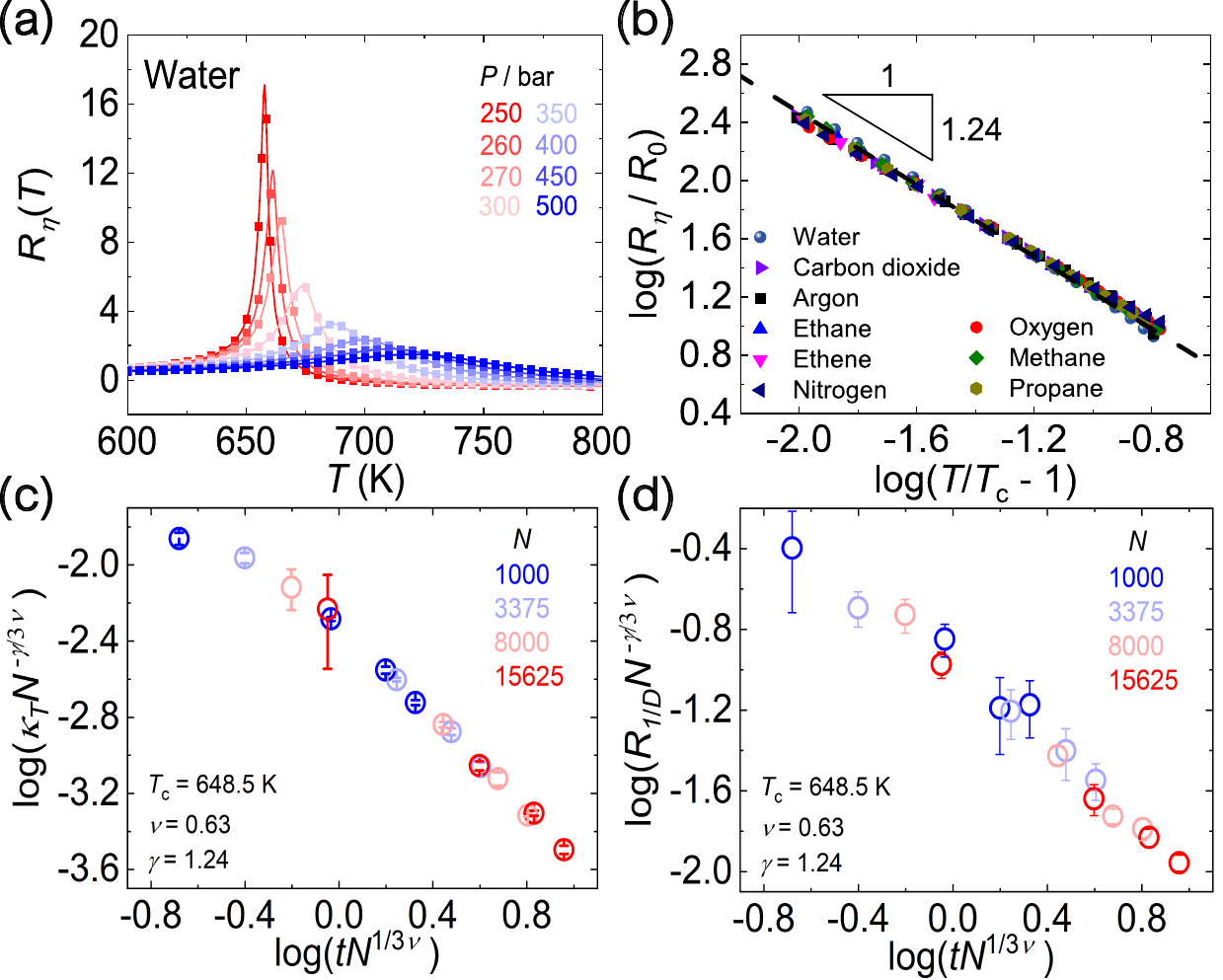}
	\caption{\label{fig:3}
		Critical scaling of thermodynamic and dynamic response functions.
		(a) Viscosity response function $R_{\eta}=\partial\log_{10}\eta/\partial(1000/T)$ of supercritical water along isobars, showing maxima near the $s=1/2$ line.
		(b) Collapse of the peak values of $R_{\eta}$ along the $s=1/2$ line for nine supercritical fluids onto the scaling form $R_{\eta}/R_0=t^{-\gamma}$, where $t=T/T_c-1$ and $\gamma=1.24$.
		(c),(d) Finite-size scaling of the isothermal compressibility $\kappa_T$ (c) and dynamic response function $R_{1/D}$ (d) for TIP4P/2005 water along the $s=1/2$ line, using the 3D Ising exponents $\nu=0.63$ and $\gamma=1.24$.
	}
\end{figure}

\textit{Critical scaling of dynamic response---}In our framework, the same liquid-like fraction $s(T,P)$ that determines the thermodynamic response also controls transport through Eq.~(\ref{eq:X}). This motivates the definition of an isobaric dynamic response function,
\begin{equation}
	\label{eq:RX}
	R_X=\left.\frac{\partial\log_{10}X}
	{\partial(1000/T)}\right|_P .
\end{equation}
Near the crossover, Eq.~(\ref{eq:X}) yields the leading activation-controlled contribution to the dynamic response,
\begin{equation}
	\label{eq:RX1}
	R_X\simeq C\left[
	E_\mathrm{ann}-E_\mathrm{a}T
	\left(\frac{\partial s}{\partial T}\right)_P
	\right],
\end{equation}
where $C=[1000k_\mathrm{B}\ln 10]^{-1}$. The second term arises from temperature-induced redistribution between liquid-like and gas-like environments and is largest near $s=1/2$, where the populations are most susceptible to temperature. Accordingly, $R_\eta$ exhibits a maximum near the $s=1/2$ temperature along each isobar [Fig.~\ref{fig:3}(a)].

Using NIST viscosity data for nine SCFs~\cite{Lemmon2026NIST}, we find that the peak values collapse onto
\begin{equation}
	\label{eq:Rscaling}
	R_\eta\sim t^{-\gamma},
\end{equation}
where $t=T/T_c-1$ and $\gamma=1.24$ is the susceptibility exponent of the 3D Ising universality class [Fig.~\ref{fig:3}(b)]. This behavior differs from the weak critical enhancement $\eta\sim t^{-\nu z_\eta}$, where $\nu=0.63$ and $z_\eta\simeq0.068$~\cite{kawasaki1970,hohenberg1977,sengers1985,hao2005critical,barmatz2007}. The former reflects the critical redistribution of local populations, whereas the latter arises from critical momentum transport.

Finite-size scaling (FSS) of supercritical TIP4P/2005 water provides an independent test of the proposed link between transport response and critical thermodynamic fluctuations~\cite{fisher1972,wilding1996}:
\begin{equation}
	\label{eq:fss}
	R_{1/D}(t,N)=N^{\gamma/3\nu}
	\mathcal{F}\!\left(tN^{1/3\nu}\right).
\end{equation}
Both $\kappa_T$ and $R_{1/D}$ collapse with $\nu=0.63$ and $\gamma=1.24$ at a common critical
temperature $T_c=648.5$ K [Figs.~\ref{fig:3}(c) and \ref{fig:3}(d)], demonstrating that the dynamic response inherits the 3D Ising scaling of the thermodynamic susceptibility~\cite{qian2026ising}.

\begin{figure}[t!]
	\centering
	\includegraphics[width=\columnwidth]{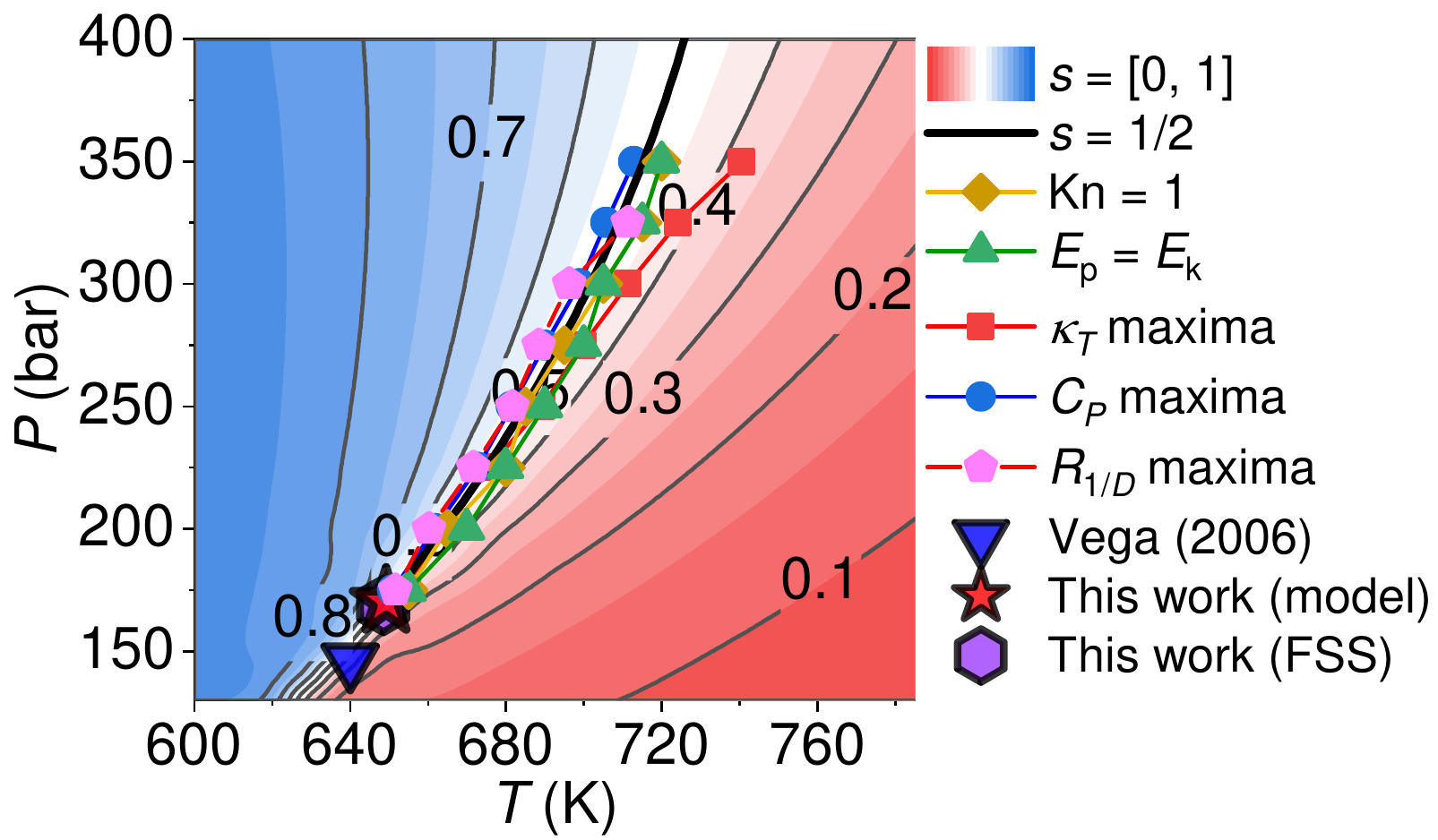}
	\caption{\label{fig:4}
		Unified phase diagram of supercritical water.
		Color map of the liquid-like fraction $s$ in the $T$--$P$ plane; solid lines are contours of constant $s$. Symbols denote independent crossover criteria from the Knudsen number $\mathrm{Kn}=1$ (diamonds), energetic balance $E_{\mathrm p}=E_{\mathrm k}$ (upward triangles), maxima of $\kappa_T$ (squares), maxima of $C_P$ (circles), and maxima of $R_{1/D}$ (pentagons).
		The critical point predicted by the two-state framework (star) and that obtained from finite-size scaling	($T_c=648.5$ K, $P_c=16.88$ MPa; hexagon) agree with the reported critical point of TIP4P/2005 water	(downward triangle)~\cite{vega2006}.
	}
\end{figure}

\textit{Discussion---}Our results identify supercritical transport as a continuous crossover between activated barrier crossing in liquid-like local environments and barrierless collisions in gas-like environments. Their relative populations vary continuously with temperature and pressure, and macroscopic transport emerges from an annealed ensemble of activated liquid-like and collision-dominated gas-like contributions. This picture explains both the coexisting kinetic modes observed by inelastic X-ray scattering~\cite{sun2020,sun2021} and the pressure-driven Gaussian-to-Lorentzian crossover measured by quasi-elastic neutron scattering~\cite{ranieri2021diffusion,ranieri2024}. It also captures the pressure dependence of diffusion across the $s=1/2$ line (Fig.~S6), linking spectral and long-time transport crossovers to the same microscopic mechanism.

Figure~\ref{fig:4} summarizes the resulting phase diagram. Near $s=1/2$, small changes in temperature or pressure produce the largest population redistribution; accordingly, maxima of $\kappa_T$, $C_P$, and $R_{1/D}$ all track the $s=1/2$ line. The dynamic response further inherits the 3D Ising exponent $\gamma=1.24$, showing that thermodynamic and transport crossovers are governed by the same critical population fluctuations. Independent microscopic criteria support this picture. Gas-like states are characterized by a mean free path exceeding the molecular length scale, $\mathrm{Kn}=\mathrm{MFP}/a>1$, and by kinetic energy exceeding the magnitude of the intermolecular potential energy, $E_{\mathrm k}/E_{\mathrm p}>1$; liquid-like states exhibit the opposite inequalities. The crossover conditions $\mathrm{Kn}=1$ and $E_{\mathrm k}=E_{\mathrm p}$ closely track the $s=1/2$ line (Fig.~\ref{fig:4}), together with the thermodynamic and transport-response maxima. This convergence identifies the thermal redistribution between local liquid-like and gas-like environments as the organizing principle of supercritical transport.

Above the critical point, the continuous variation of $s$ gives rise to smooth thermodynamic and transport crossovers. Below $T_c$, the same free-energy landscape produces a discontinuous jump in $s$ across the liquid--gas coexistence line (Fig.~S7), thereby connecting supercritical crossovers to the first-order transition within a single physical description. Phase diagrams for water, argon, and carbon dioxide further show that this picture applies across atomic and molecular fluids despite their distinct intermolecular interactions (Fig.~S8).

Taken together, our results show that the equilibrium populations of local liquid-like and gas-like environments determine both thermodynamic response functions and the relative contributions of activated and collision-dominated kinetics.
The two-state framework thus unifies the liquid--gas transition, supercritical thermodynamic crossovers, and macroscopic transport in supercritical fluids by identifying the thermal redistribution of local populations as the common organizing principle. More broadly, it shows that critical thermodynamics can continue to organize transport beyond phase coexistence, even where the fluid remains macroscopically homogeneous and no first-order boundary exists.


\begin{acknowledgments}
\textbf{Acknowledgments.} This work was support by the National Natural Science Foundation of China (Grant Nos. 12575044 and 12175196). The authors thank the Information Technology Center of Zhejiang University for providing computational resources.
\end{acknowledgments}


\bibliography{sn-bibliography}

\begin{thebibliography}{43}%
\makeatletter
\providecommand \@ifxundefined [1]{%
 \@ifx{#1\undefined}
}%
\providecommand \@ifnum [1]{%
 \ifnum #1\expandafter \@firstoftwo
 \else \expandafter \@secondoftwo
 \fi
}%
\providecommand \@ifx [1]{%
 \ifx #1\expandafter \@firstoftwo
 \else \expandafter \@secondoftwo
 \fi
}%
\providecommand \natexlab [1]{#1}%
\providecommand \enquote  [1]{``#1''}%
\providecommand \bibnamefont  [1]{#1}%
\providecommand \bibfnamefont [1]{#1}%
\providecommand \citenamefont [1]{#1}%
\providecommand \href@noop [0]{\@secondoftwo}%
\providecommand \href [0]{\begingroup \@sanitize@url \@href}%
\providecommand \@href[1]{\@@startlink{#1}\@@href}%
\providecommand \@@href[1]{\endgroup#1\@@endlink}%
\providecommand \@sanitize@url [0]{\catcode `\\12\catcode `\$12\catcode
  `\&12\catcode `\#12\catcode `\^12\catcode `\_12\catcode `\%12\relax}%
\providecommand \@@startlink[1]{}%
\providecommand \@@endlink[0]{}%
\providecommand \url  [0]{\begingroup\@sanitize@url \@url }%
\providecommand \@url [1]{\endgroup\@href {#1}{\urlprefix }}%
\providecommand \urlprefix  [0]{URL }%
\providecommand \Eprint [0]{\href }%
\providecommand \doibase [0]{https://doi.org/}%
\providecommand \selectlanguage [0]{\@gobble}%
\providecommand \bibinfo  [0]{\@secondoftwo}%
\providecommand \bibfield  [0]{\@secondoftwo}%
\providecommand \translation [1]{[#1]}%
\providecommand \BibitemOpen [0]{}%
\providecommand \bibitemStop [0]{}%
\providecommand \bibitemNoStop [0]{.\EOS\space}%
\providecommand \EOS [0]{\spacefactor3000\relax}%
\providecommand \BibitemShut  [1]{\csname bibitem#1\endcsname}%
\let\auto@bib@innerbib\@empty
\bibitem [{\citenamefont {van~der Waals}(1873)}]{vanderWaals1873}%
  \BibitemOpen
  \bibfield  {author} {\bibinfo {author} {\bibfnamefont {J.~D.}\ \bibnamefont
  {van~der Waals}},\ }\emph {\bibinfo {title} {Over de Continuiteit van den
  Gas- en Vloeistoftoestand (On the Continuity of the Gaseous and Liquid
  States)}},\ \href@noop {} {\bibinfo {type} {Ph.d. thesis}},\ \bibinfo
  {school} {Universiteit Leiden} (\bibinfo {year} {1873}),\ \bibinfo {note}
  {originally published in Dutch}\BibitemShut {NoStop}%
\bibitem [{\citenamefont {Yang}\ and\ \citenamefont
  {Lee}(1952)}]{yang1952statistical}%
  \BibitemOpen
  \bibfield  {author} {\bibinfo {author} {\bibfnamefont {C.-N.}\ \bibnamefont
  {Yang}}\ and\ \bibinfo {author} {\bibfnamefont {T.-D.}\ \bibnamefont {Lee}},\
  }\bibfield  {title} {\bibinfo {title} {Statistical theory of equations of
  state and phase transitions. {I}. theory of condensation},\ }\href@noop {}
  {\bibfield  {journal} {\bibinfo  {journal} {Phys. Rev.}\ }\textbf {\bibinfo
  {volume} {87}},\ \bibinfo {pages} {404} (\bibinfo {year} {1952})}\BibitemShut
  {NoStop}%
\bibitem [{\citenamefont {Lee}\ and\ \citenamefont
  {Yang}(1952)}]{lee1952statistical}%
  \BibitemOpen
  \bibfield  {author} {\bibinfo {author} {\bibfnamefont {T.-D.}\ \bibnamefont
  {Lee}}\ and\ \bibinfo {author} {\bibfnamefont {C.-N.}\ \bibnamefont {Yang}},\
  }\bibfield  {title} {\bibinfo {title} {Statistical theory of equations of
  state and phase transitions. {II}. lattice gas and {Ising} model},\
  }\href@noop {} {\bibfield  {journal} {\bibinfo  {journal} {Phys. Rev.}\
  }\textbf {\bibinfo {volume} {87}},\ \bibinfo {pages} {410} (\bibinfo {year}
  {1952})}\BibitemShut {NoStop}%
\bibitem [{\citenamefont {Simeoni}\ \emph {et~al.}(2010)\citenamefont
  {Simeoni}, \citenamefont {Bryk}, \citenamefont {Gorelli}, \citenamefont
  {Krisch}, \citenamefont {Ruocco}, \citenamefont {Santoro},\ and\
  \citenamefont {Scopigno}}]{simeoni2010}%
  \BibitemOpen
  \bibfield  {author} {\bibinfo {author} {\bibfnamefont {G.~G.}\ \bibnamefont
  {Simeoni}}, \bibinfo {author} {\bibfnamefont {T.}~\bibnamefont {Bryk}},
  \bibinfo {author} {\bibfnamefont {F.~A.}\ \bibnamefont {Gorelli}}, \bibinfo
  {author} {\bibfnamefont {M.}~\bibnamefont {Krisch}}, \bibinfo {author}
  {\bibfnamefont {G.}~\bibnamefont {Ruocco}}, \bibinfo {author} {\bibfnamefont
  {M.}~\bibnamefont {Santoro}},\ and\ \bibinfo {author} {\bibfnamefont
  {T.}~\bibnamefont {Scopigno}},\ }\bibfield  {title} {\bibinfo {title} {The
  {{Widom}} line as the crossover between liquid-like and gas-like behaviour in
  supercritical fluids},\ }\href {https://doi.org/10.1038/nphys1683} {\bibfield
   {journal} {\bibinfo  {journal} {Nat. Phys.}\ }\textbf {\bibinfo {volume}
  {6}},\ \bibinfo {pages} {503} (\bibinfo {year} {2010})}\BibitemShut {NoStop}%
\bibitem [{\citenamefont {Gallo}\ \emph {et~al.}(2014)\citenamefont {Gallo},
  \citenamefont {Corradini},\ and\ \citenamefont {Rovere}}]{gallo2014}%
  \BibitemOpen
  \bibfield  {author} {\bibinfo {author} {\bibfnamefont {P.}~\bibnamefont
  {Gallo}}, \bibinfo {author} {\bibfnamefont {D.}~\bibnamefont {Corradini}},\
  and\ \bibinfo {author} {\bibfnamefont {M.}~\bibnamefont {Rovere}},\
  }\bibfield  {title} {\bibinfo {title} {Widom line and dynamical crossovers as
  routes to understand supercritical water},\ }\href
  {https://doi.org/10.1038/ncomms6806} {\bibfield  {journal} {\bibinfo
  {journal} {Nature Communications}\ }\textbf {\bibinfo {volume} {5}},\
  \bibinfo {pages} {5806} (\bibinfo {year} {2014})}\BibitemShut {NoStop}%
\bibitem [{\citenamefont {Li}\ and\ \citenamefont
  {Jin}(2024)}]{li2024thermodynamic}%
  \BibitemOpen
  \bibfield  {author} {\bibinfo {author} {\bibfnamefont {X.}~\bibnamefont
  {Li}}\ and\ \bibinfo {author} {\bibfnamefont {Y.}~\bibnamefont {Jin}},\
  }\bibfield  {title} {\bibinfo {title} {Thermodynamic crossovers in
  supercritical fluids},\ }\href@noop {} {\bibfield  {journal} {\bibinfo
  {journal} {Proc. Natl. Acad. Sci. U.S.A.}\ }\textbf {\bibinfo {volume}
  {121}},\ \bibinfo {pages} {e2400313121} (\bibinfo {year} {2024})}\BibitemShut
  {NoStop}%
\bibitem [{\citenamefont {Ouyang}\ \emph {et~al.}(2024)\citenamefont {Ouyang},
  \citenamefont {Ye},\ and\ \citenamefont {Li}}]{ouyang2024}%
  \BibitemOpen
  \bibfield  {author} {\bibinfo {author} {\bibfnamefont {X.-Y.}\ \bibnamefont
  {Ouyang}}, \bibinfo {author} {\bibfnamefont {Q.-J.}\ \bibnamefont {Ye}},\
  and\ \bibinfo {author} {\bibfnamefont {X.-Z.}\ \bibnamefont {Li}},\
  }\bibfield  {title} {\bibinfo {title} {Complex phase diagram and
  supercritical matter},\ }\href {https://doi.org/10.1103/PhysRevE.109.024118}
  {\bibfield  {journal} {\bibinfo  {journal} {Phys. Rev. E}\ }\textbf {\bibinfo
  {volume} {109}},\ \bibinfo {pages} {024118} (\bibinfo {year}
  {2024})}\BibitemShut {NoStop}%
\bibitem [{\citenamefont {Rowley}\ and\ \citenamefont
  {Painter}(1997)}]{rowley1997diffusion}%
  \BibitemOpen
  \bibfield  {author} {\bibinfo {author} {\bibfnamefont {R.}~\bibnamefont
  {Rowley}}\ and\ \bibinfo {author} {\bibfnamefont {M.}~\bibnamefont
  {Painter}},\ }\bibfield  {title} {\bibinfo {title} {Diffusion and viscosity
  equations of state for a {Lennard-Jones} fluid obtained from molecular
  dynamics simulations},\ }\href@noop {} {\bibfield  {journal} {\bibinfo
  {journal} {Int. J. Thermophys.}\ }\textbf {\bibinfo {volume} {18}},\ \bibinfo
  {pages} {1109} (\bibinfo {year} {1997})}\BibitemShut {NoStop}%
\bibitem [{\citenamefont {Woodcock}(2006)}]{woodcock2006equation}%
  \BibitemOpen
  \bibfield  {author} {\bibinfo {author} {\bibfnamefont {L.~V.}\ \bibnamefont
  {Woodcock}},\ }\bibfield  {title} {\bibinfo {title} {Equation of state for
  the viscosity of {Lennard-Jones} fluids},\ }\href@noop {} {\bibfield
  {journal} {\bibinfo  {journal} {AIChE J.}\ }\textbf {\bibinfo {volume}
  {52}},\ \bibinfo {pages} {438} (\bibinfo {year} {2006})}\BibitemShut
  {NoStop}%
\bibitem [{\citenamefont {Watson}\ \emph {et~al.}(1980)\citenamefont {Watson},
  \citenamefont {Basu},\ and\ \citenamefont {Sengers}}]{watson1980}%
  \BibitemOpen
  \bibfield  {author} {\bibinfo {author} {\bibfnamefont {J.~T.~R.}\
  \bibnamefont {Watson}}, \bibinfo {author} {\bibfnamefont {R.~S.}\
  \bibnamefont {Basu}},\ and\ \bibinfo {author} {\bibfnamefont {J.~V.}\
  \bibnamefont {Sengers}},\ }\bibfield  {title} {\bibinfo {title} {{An Improved
  Representative Equation for the Dynamic Viscosity of Water Substance}},\
  }\href {https://doi.org/10.1063/1.555631} {\bibfield  {journal} {\bibinfo
  {journal} {J. Phys. Chem. Ref. Data}\ }\textbf {\bibinfo {volume} {9}},\
  \bibinfo {pages} {1255} (\bibinfo {year} {1980})}\BibitemShut {NoStop}%
\bibitem [{\citenamefont {Huber}\ \emph {et~al.}(2009)\citenamefont {Huber},
  \citenamefont {Perkins}, \citenamefont {Laesecke}, \citenamefont {Friend},
  \citenamefont {Sengers}, \citenamefont {Assael}, \citenamefont {Metaxa},
  \citenamefont {Vogel}, \citenamefont {Mareš},\ and\ \citenamefont
  {Miyagawa}}]{huber2009}%
  \BibitemOpen
  \bibfield  {author} {\bibinfo {author} {\bibfnamefont {M.~L.}\ \bibnamefont
  {Huber}}, \bibinfo {author} {\bibfnamefont {R.~A.}\ \bibnamefont {Perkins}},
  \bibinfo {author} {\bibfnamefont {A.}~\bibnamefont {Laesecke}}, \bibinfo
  {author} {\bibfnamefont {D.~G.}\ \bibnamefont {Friend}}, \bibinfo {author}
  {\bibfnamefont {J.~V.}\ \bibnamefont {Sengers}}, \bibinfo {author}
  {\bibfnamefont {M.~J.}\ \bibnamefont {Assael}}, \bibinfo {author}
  {\bibfnamefont {I.~N.}\ \bibnamefont {Metaxa}}, \bibinfo {author}
  {\bibfnamefont {E.}~\bibnamefont {Vogel}}, \bibinfo {author} {\bibfnamefont
  {R.}~\bibnamefont {Mareš}},\ and\ \bibinfo {author} {\bibfnamefont
  {K.}~\bibnamefont {Miyagawa}},\ }\bibfield  {title} {\bibinfo {title} {{New
  International Formulation for the Viscosity of H$_2$O}},\ }\href
  {https://doi.org/10.1063/1.3088050} {\bibfield  {journal} {\bibinfo
  {journal} {J. Phys. Chem. Ref. Data}\ }\textbf {\bibinfo {volume} {38}},\
  \bibinfo {pages} {101} (\bibinfo {year} {2009})}\BibitemShut {NoStop}%
\bibitem [{\citenamefont {Fenghour}\ \emph {et~al.}(1998)\citenamefont
  {Fenghour}, \citenamefont {Wakeham},\ and\ \citenamefont
  {Vesovic}}]{fenghour1998viscosity}%
  \BibitemOpen
  \bibfield  {author} {\bibinfo {author} {\bibfnamefont {A.}~\bibnamefont
  {Fenghour}}, \bibinfo {author} {\bibfnamefont {W.~A.}\ \bibnamefont
  {Wakeham}},\ and\ \bibinfo {author} {\bibfnamefont {V.}~\bibnamefont
  {Vesovic}},\ }\bibfield  {title} {\bibinfo {title} {The viscosity of carbon
  dioxide},\ }\href@noop {} {\bibfield  {journal} {\bibinfo  {journal} {J.
  Phys. Chem. Ref. Data.}\ }\textbf {\bibinfo {volume} {27}},\ \bibinfo {pages}
  {31} (\bibinfo {year} {1998})}\BibitemShut {NoStop}%
\bibitem [{\citenamefont {Sun}\ \emph {et~al.}(2020)\citenamefont {Sun},
  \citenamefont {Hastings}, \citenamefont {Ishikawa}, \citenamefont {Baron},\
  and\ \citenamefont {Monaco}}]{sun2020}%
  \BibitemOpen
  \bibfield  {author} {\bibinfo {author} {\bibfnamefont {P.}~\bibnamefont
  {Sun}}, \bibinfo {author} {\bibfnamefont {J.~B.}\ \bibnamefont {Hastings}},
  \bibinfo {author} {\bibfnamefont {D.}~\bibnamefont {Ishikawa}}, \bibinfo
  {author} {\bibfnamefont {A.~Q.~R.}\ \bibnamefont {Baron}},\ and\ \bibinfo
  {author} {\bibfnamefont {G.}~\bibnamefont {Monaco}},\ }\bibfield  {title}
  {\bibinfo {title} {Two-{{Component Dynamics}} and the {{Liquidlike}} to
  {{Gaslike Crossover}} in {{Supercritical Water}}},\ }\href
  {https://doi.org/10.1103/PhysRevLett.125.256001} {\bibfield  {journal}
  {\bibinfo  {journal} {Phys. Rev. Lett.}\ }\textbf {\bibinfo {volume} {125}},\
  \bibinfo {pages} {256001} (\bibinfo {year} {2020})}\BibitemShut {NoStop}%
\bibitem [{\citenamefont {Ranieri}\ \emph {et~al.}(2024)\citenamefont
  {Ranieri}, \citenamefont {Formisano}, \citenamefont {Gorelli}, \citenamefont
  {Santoro}, \citenamefont {Koza}, \citenamefont {De~Francesco},\ and\
  \citenamefont {Bove}}]{ranieri2024}%
  \BibitemOpen
  \bibfield  {author} {\bibinfo {author} {\bibfnamefont {U.}~\bibnamefont
  {Ranieri}}, \bibinfo {author} {\bibfnamefont {F.}~\bibnamefont {Formisano}},
  \bibinfo {author} {\bibfnamefont {F.~A.}\ \bibnamefont {Gorelli}}, \bibinfo
  {author} {\bibfnamefont {M.}~\bibnamefont {Santoro}}, \bibinfo {author}
  {\bibfnamefont {M.~M.}\ \bibnamefont {Koza}}, \bibinfo {author}
  {\bibfnamefont {A.}~\bibnamefont {De~Francesco}},\ and\ \bibinfo {author}
  {\bibfnamefont {L.~E.}\ \bibnamefont {Bove}},\ }\bibfield  {title} {\bibinfo
  {title} {Crossover from gas-like to liquid-like molecular diffusion in a
  simple supercritical fluid},\ }\href
  {https://doi.org/10.1038/s41467-024-47961-7} {\bibfield  {journal} {\bibinfo
  {journal} {Nat. Commun.}\ }\textbf {\bibinfo {volume} {15}},\ \bibinfo
  {pages} {4142} (\bibinfo {year} {2024})}\BibitemShut {NoStop}%
\bibitem [{\citenamefont {Rizk}\ \emph {et~al.}(2022)\citenamefont {Rizk},
  \citenamefont {Gelin}, \citenamefont {Biance},\ and\ \citenamefont
  {Joly}}]{rizk2022}%
  \BibitemOpen
  \bibfield  {author} {\bibinfo {author} {\bibfnamefont {F.}~\bibnamefont
  {Rizk}}, \bibinfo {author} {\bibfnamefont {S.}~\bibnamefont {Gelin}},
  \bibinfo {author} {\bibfnamefont {A.-L.}\ \bibnamefont {Biance}},\ and\
  \bibinfo {author} {\bibfnamefont {L.}~\bibnamefont {Joly}},\ }\bibfield
  {title} {\bibinfo {title} {Microscopic origins of the viscosity of a
  {Lennard-Jones} liquid},\ }\href
  {https://doi.org/10.1103/PhysRevLett.129.074503} {\bibfield  {journal}
  {\bibinfo  {journal} {Phys. Rev. Lett.}\ }\textbf {\bibinfo {volume} {129}},\
  \bibinfo {pages} {074503} (\bibinfo {year} {2022})}\BibitemShut {NoStop}%
\bibitem [{\citenamefont {Bernabei}\ \emph {et~al.}(2008)\citenamefont
  {Bernabei}, \citenamefont {Botti}, \citenamefont {Bruni}, \citenamefont
  {Ricci},\ and\ \citenamefont {Soper}}]{bernabei2008percolation}%
  \BibitemOpen
  \bibfield  {author} {\bibinfo {author} {\bibfnamefont {M.}~\bibnamefont
  {Bernabei}}, \bibinfo {author} {\bibfnamefont {A.}~\bibnamefont {Botti}},
  \bibinfo {author} {\bibfnamefont {F.}~\bibnamefont {Bruni}}, \bibinfo
  {author} {\bibfnamefont {M.~A.}\ \bibnamefont {Ricci}},\ and\ \bibinfo
  {author} {\bibfnamefont {A.~K.}\ \bibnamefont {Soper}},\ }\bibfield  {title}
  {\bibinfo {title} {Percolation and three-dimensional structure of
  supercritical water},\ }\href@noop {} {\bibfield  {journal} {\bibinfo
  {journal} {Phys. Rev. E}\ }\textbf {\bibinfo {volume} {78}},\ \bibinfo
  {pages} {021505} (\bibinfo {year} {2008})}\BibitemShut {NoStop}%
\bibitem [{\citenamefont {Ha}\ \emph {et~al.}(2019)\citenamefont {Ha},
  \citenamefont {Yoon}, \citenamefont {Tlusty}, \citenamefont {Jho},\ and\
  \citenamefont {Lee}}]{ha2019universality}%
  \BibitemOpen
  \bibfield  {author} {\bibinfo {author} {\bibfnamefont {M.~Y.}\ \bibnamefont
  {Ha}}, \bibinfo {author} {\bibfnamefont {T.~J.}\ \bibnamefont {Yoon}},
  \bibinfo {author} {\bibfnamefont {T.}~\bibnamefont {Tlusty}}, \bibinfo
  {author} {\bibfnamefont {Y.}~\bibnamefont {Jho}},\ and\ \bibinfo {author}
  {\bibfnamefont {W.~B.}\ \bibnamefont {Lee}},\ }\bibfield  {title} {\bibinfo
  {title} {Universality, scaling, and collapse in supercritical fluids},\
  }\href@noop {} {\bibfield  {journal} {\bibinfo  {journal} {J. Phys. Chem.
  Lett.}\ }\textbf {\bibinfo {volume} {11}},\ \bibinfo {pages} {451} (\bibinfo
  {year} {2019})}\BibitemShut {NoStop}%
\bibitem [{\citenamefont {Simeski}\ and\ \citenamefont
  {Ihme}(2023)}]{simeski2023supercritical}%
  \BibitemOpen
  \bibfield  {author} {\bibinfo {author} {\bibfnamefont {F.}~\bibnamefont
  {Simeski}}\ and\ \bibinfo {author} {\bibfnamefont {M.}~\bibnamefont {Ihme}},\
  }\bibfield  {title} {\bibinfo {title} {Supercritical fluids behave as complex
  networks},\ }\href@noop {} {\bibfield  {journal} {\bibinfo  {journal} {Nat.
  Commun.}\ }\textbf {\bibinfo {volume} {14}},\ \bibinfo {pages} {1996}
  (\bibinfo {year} {2023})}\BibitemShut {NoStop}%
\bibitem [{\citenamefont {Majumdar}\ \emph {et~al.}(2024)\citenamefont
  {Majumdar}, \citenamefont {Li}, \citenamefont {Muhunthan}, \citenamefont
  {Sp{\"a}h}, \citenamefont {Song}, \citenamefont {Sun}, \citenamefont
  {Chollet}, \citenamefont {Sokaras}, \citenamefont {Zhu},\ and\ \citenamefont
  {Ihme}}]{majumdar2024direct}%
  \BibitemOpen
  \bibfield  {author} {\bibinfo {author} {\bibfnamefont {A.}~\bibnamefont
  {Majumdar}}, \bibinfo {author} {\bibfnamefont {H.}~\bibnamefont {Li}},
  \bibinfo {author} {\bibfnamefont {P.}~\bibnamefont {Muhunthan}}, \bibinfo
  {author} {\bibfnamefont {A.}~\bibnamefont {Sp{\"a}h}}, \bibinfo {author}
  {\bibfnamefont {S.}~\bibnamefont {Song}}, \bibinfo {author} {\bibfnamefont
  {Y.}~\bibnamefont {Sun}}, \bibinfo {author} {\bibfnamefont {M.}~\bibnamefont
  {Chollet}}, \bibinfo {author} {\bibfnamefont {D.}~\bibnamefont {Sokaras}},
  \bibinfo {author} {\bibfnamefont {D.}~\bibnamefont {Zhu}},\ and\ \bibinfo
  {author} {\bibfnamefont {M.}~\bibnamefont {Ihme}},\ }\bibfield  {title}
  {\bibinfo {title} {Direct observation of ultrafast cluster dynamics in
  supercritical carbon dioxide using x-ray photon correlation spectroscopy},\
  }\href@noop {} {\bibfield  {journal} {\bibinfo  {journal} {Nat. Commun.}\
  }\textbf {\bibinfo {volume} {15}},\ \bibinfo {pages} {10540} (\bibinfo {year}
  {2024})}\BibitemShut {NoStop}%
\bibitem [{\citenamefont {Yang}\ \emph {et~al.}(2026)\citenamefont {Yang},
  \citenamefont {Pang}, \citenamefont {Qiao}, \citenamefont {Hu}, \citenamefont
  {Dong}, \citenamefont {Shi},\ and\ \citenamefont {Chen}}]{Yang2026Eigen}%
  \BibitemOpen
  \bibfield  {author} {\bibinfo {author} {\bibfnamefont {L.}~\bibnamefont
  {Yang}}, \bibinfo {author} {\bibfnamefont {Z.}~\bibnamefont {Pang}}, \bibinfo
  {author} {\bibfnamefont {C.}~\bibnamefont {Qiao}}, \bibinfo {author}
  {\bibfnamefont {G.}~\bibnamefont {Hu}}, \bibinfo {author} {\bibfnamefont
  {J.}~\bibnamefont {Dong}}, \bibinfo {author} {\bibfnamefont {R.}~\bibnamefont
  {Shi}},\ and\ \bibinfo {author} {\bibfnamefont {X.}~\bibnamefont {Chen}},\
  }\bibfield  {title} {\bibinfo {title} {Eigen-microstate condensation and
  critical phenomena in the {Lennard-Jones} fluid},\ }\href
  {https://doi.org/10.1063/5.0297847} {\bibfield  {journal} {\bibinfo
  {journal} {J. Chem. Phys.}\ }\textbf {\bibinfo {volume} {164}},\ \bibinfo
  {pages} {174501} (\bibinfo {year} {2026})}\BibitemShut {NoStop}%
\bibitem [{\citenamefont {Yoon}\ \emph {et~al.}(2017)\citenamefont {Yoon},
  \citenamefont {Ha}, \citenamefont {Lee},\ and\ \citenamefont
  {Lee}}]{yoon2017monte}%
  \BibitemOpen
  \bibfield  {author} {\bibinfo {author} {\bibfnamefont {T.~J.}\ \bibnamefont
  {Yoon}}, \bibinfo {author} {\bibfnamefont {M.~Y.}\ \bibnamefont {Ha}},
  \bibinfo {author} {\bibfnamefont {W.~B.}\ \bibnamefont {Lee}},\ and\ \bibinfo
  {author} {\bibfnamefont {Y.-W.}\ \bibnamefont {Lee}},\ }\bibfield  {title}
  {\bibinfo {title} {Monte carlo simulations on the local density
  inhomogeneities of sub-and supercritical carbon dioxide: Statistical analysis
  based on the voronoi tessellation},\ }\href@noop {} {\bibfield  {journal}
  {\bibinfo  {journal} {J. Supercrit. Fluids}\ }\textbf {\bibinfo {volume}
  {119}},\ \bibinfo {pages} {36} (\bibinfo {year} {2017})}\BibitemShut
  {NoStop}%
\bibitem [{\citenamefont {Yoon}\ \emph {et~al.}(2019)\citenamefont {Yoon},
  \citenamefont {Ha}, \citenamefont {Lee},\ and\ \citenamefont
  {Lee}}]{yoon2019corresponding}%
  \BibitemOpen
  \bibfield  {author} {\bibinfo {author} {\bibfnamefont {T.~J.}\ \bibnamefont
  {Yoon}}, \bibinfo {author} {\bibfnamefont {M.~Y.}\ \bibnamefont {Ha}},
  \bibinfo {author} {\bibfnamefont {W.~B.}\ \bibnamefont {Lee}},\ and\ \bibinfo
  {author} {\bibfnamefont {Y.-W.}\ \bibnamefont {Lee}},\ }\bibfield  {title}
  {\bibinfo {title} {A corresponding-state framework for the structural
  transition of supercritical fluids across the {Widom} delta},\ }\href@noop {}
  {\bibfield  {journal} {\bibinfo  {journal} {J. Chem. Phys.}\ }\textbf
  {\bibinfo {volume} {150}} (\bibinfo {year} {2019})}\BibitemShut {NoStop}%
\bibitem [{\citenamefont {Shi}\ and\ \citenamefont
  {Tanaka}(2020)}]{shi2020anomalies}%
  \BibitemOpen
  \bibfield  {author} {\bibinfo {author} {\bibfnamefont {R.}~\bibnamefont
  {Shi}}\ and\ \bibinfo {author} {\bibfnamefont {H.}~\bibnamefont {Tanaka}},\
  }\bibfield  {title} {\bibinfo {title} {The anomalies and criticality of
  liquid water},\ }\href {https://doi.org/10.1073/pnas.2008426117} {\bibfield
  {journal} {\bibinfo  {journal} {Proc. Natl. Acad. Sci. U.S.A.}\ }\textbf
  {\bibinfo {volume} {117}},\ \bibinfo {pages} {26591} (\bibinfo {year}
  {2020})}\BibitemShut {NoStop}%
\bibitem [{\citenamefont {Debenedetti}\ \emph {et~al.}(2020)\citenamefont
  {Debenedetti}, \citenamefont {Sciortino},\ and\ \citenamefont
  {Zerze}}]{debenedetti2020second}%
  \BibitemOpen
  \bibfield  {author} {\bibinfo {author} {\bibfnamefont {P.~G.}\ \bibnamefont
  {Debenedetti}}, \bibinfo {author} {\bibfnamefont {F.}~\bibnamefont
  {Sciortino}},\ and\ \bibinfo {author} {\bibfnamefont {G.~H.}\ \bibnamefont
  {Zerze}},\ }\bibfield  {title} {\bibinfo {title} {Second critical point in
  two realistic models of water},\ }\href@noop {} {\bibfield  {journal}
  {\bibinfo  {journal} {Science}\ }\textbf {\bibinfo {volume} {369}},\ \bibinfo
  {pages} {289} (\bibinfo {year} {2020})}\BibitemShut {NoStop}%
\bibitem [{\citenamefont {Yu}\ \emph {et~al.}(2023)\citenamefont {Yu},
  \citenamefont {Shi},\ and\ \citenamefont {Tanaka}}]{yu2023unified}%
  \BibitemOpen
  \bibfield  {author} {\bibinfo {author} {\bibfnamefont {Z.}~\bibnamefont
  {Yu}}, \bibinfo {author} {\bibfnamefont {R.}~\bibnamefont {Shi}},\ and\
  \bibinfo {author} {\bibfnamefont {H.}~\bibnamefont {Tanaka}},\ }\bibfield
  {title} {\bibinfo {title} {A unified description of the liquid structure,
  static and dynamic anomalies, and criticality of {TIP4P/2005} water by a
  hierarchical two-state model},\ }\href@noop {} {\bibfield  {journal}
  {\bibinfo  {journal} {J. Phys. Chem. B}\ }\textbf {\bibinfo {volume} {127}},\
  \bibinfo {pages} {3452} (\bibinfo {year} {2023})}\BibitemShut {NoStop}%
\bibitem [{\citenamefont {You}\ \emph {et~al.}(2026)\citenamefont {You},
  \citenamefont {Ladd-Parada}, \citenamefont {Nam}, \citenamefont {Karina},
  \citenamefont {Lee}, \citenamefont {Shin}, \citenamefont {Yang},
  \citenamefont {Han}, \citenamefont {Jeong}, \citenamefont {Park} \emph
  {et~al.}}]{you2026experimental}%
  \BibitemOpen
  \bibfield  {author} {\bibinfo {author} {\bibfnamefont {S.}~\bibnamefont
  {You}}, \bibinfo {author} {\bibfnamefont {M.}~\bibnamefont {Ladd-Parada}},
  \bibinfo {author} {\bibfnamefont {K.}~\bibnamefont {Nam}}, \bibinfo {author}
  {\bibfnamefont {A.}~\bibnamefont {Karina}}, \bibinfo {author} {\bibfnamefont
  {S.}~\bibnamefont {Lee}}, \bibinfo {author} {\bibfnamefont {M.}~\bibnamefont
  {Shin}}, \bibinfo {author} {\bibfnamefont {C.}~\bibnamefont {Yang}}, \bibinfo
  {author} {\bibfnamefont {Y.}~\bibnamefont {Han}}, \bibinfo {author}
  {\bibfnamefont {S.}~\bibnamefont {Jeong}}, \bibinfo {author} {\bibfnamefont
  {K.}~\bibnamefont {Park}}, \emph {et~al.},\ }\bibfield  {title} {\bibinfo
  {title} {Experimental evidence of a liquid-liquid critical point in
  supercooled water},\ }\href@noop {} {\bibfield  {journal} {\bibinfo
  {journal} {Science}\ }\textbf {\bibinfo {volume} {391}},\ \bibinfo {pages}
  {1387} (\bibinfo {year} {2026})}\BibitemShut {NoStop}%
\bibitem [{\citenamefont {Russo}\ and\ \citenamefont
  {Tanaka}(2014)}]{russo2014understanding}%
  \BibitemOpen
  \bibfield  {author} {\bibinfo {author} {\bibfnamefont {J.}~\bibnamefont
  {Russo}}\ and\ \bibinfo {author} {\bibfnamefont {H.}~\bibnamefont {Tanaka}},\
  }\bibfield  {title} {\bibinfo {title} {Understanding water’s anomalies with
  locally favoured structures},\ }\href@noop {} {\bibfield  {journal} {\bibinfo
   {journal} {Nat. Commun.}\ }\textbf {\bibinfo {volume} {5}},\ \bibinfo
  {pages} {3556} (\bibinfo {year} {2014})}\BibitemShut {NoStop}%
\bibitem [{\citenamefont {Singh}\ \emph {et~al.}(2016)\citenamefont {Singh},
  \citenamefont {Biddle}, \citenamefont {Debenedetti},\ and\ \citenamefont
  {Anisimov}}]{singh2016two}%
  \BibitemOpen
  \bibfield  {author} {\bibinfo {author} {\bibfnamefont {R.~S.}\ \bibnamefont
  {Singh}}, \bibinfo {author} {\bibfnamefont {J.~W.}\ \bibnamefont {Biddle}},
  \bibinfo {author} {\bibfnamefont {P.~G.}\ \bibnamefont {Debenedetti}},\ and\
  \bibinfo {author} {\bibfnamefont {M.~A.}\ \bibnamefont {Anisimov}},\
  }\bibfield  {title} {\bibinfo {title} {Two-state thermodynamics and the
  possibility of a liquid-liquid phase transition in supercooled {TIP4P/2005}
  water},\ }\href@noop {} {\bibfield  {journal} {\bibinfo  {journal} {J. Chem.
  Phys.}\ }\textbf {\bibinfo {volume} {144}} (\bibinfo {year}
  {2016})}\BibitemShut {NoStop}%
\bibitem [{\citenamefont {Shi}\ \emph {et~al.}(2018)\citenamefont {Shi},
  \citenamefont {Russo},\ and\ \citenamefont {Tanaka}}]{shi2018common}%
  \BibitemOpen
  \bibfield  {author} {\bibinfo {author} {\bibfnamefont {R.}~\bibnamefont
  {Shi}}, \bibinfo {author} {\bibfnamefont {J.}~\bibnamefont {Russo}},\ and\
  \bibinfo {author} {\bibfnamefont {H.}~\bibnamefont {Tanaka}},\ }\bibfield
  {title} {\bibinfo {title} {Common microscopic structural origin for water’s
  thermodynamic and dynamic anomalies},\ }\href@noop {} {\bibfield  {journal}
  {\bibinfo  {journal} {J. Chem. Phys.}\ }\textbf {\bibinfo {volume} {149}}
  (\bibinfo {year} {2018})}\BibitemShut {NoStop}%
\bibitem [{\citenamefont {Caupin}\ and\ \citenamefont
  {Anisimov}(2019)}]{caupin2019thermodynamics}%
  \BibitemOpen
  \bibfield  {author} {\bibinfo {author} {\bibfnamefont {F.}~\bibnamefont
  {Caupin}}\ and\ \bibinfo {author} {\bibfnamefont {M.~A.}\ \bibnamefont
  {Anisimov}},\ }\bibfield  {title} {\bibinfo {title} {Thermodynamics of
  supercooled and stretched water: Unifying two-structure description and
  liquid-vapor spinodal},\ }\href@noop {} {\bibfield  {journal} {\bibinfo
  {journal} {J. Chem. Phys.}\ }\textbf {\bibinfo {volume} {151}} (\bibinfo
  {year} {2019})}\BibitemShut {NoStop}%
\bibitem [{\citenamefont {Lemmon}\ \emph {et~al.}(2024)\citenamefont {Lemmon},
  \citenamefont {Bell}, \citenamefont {Huber},\ and\ \citenamefont
  {McLinden}}]{Lemmon2026NIST}%
  \BibitemOpen
  \bibfield  {author} {\bibinfo {author} {\bibfnamefont {E.~W.}\ \bibnamefont
  {Lemmon}}, \bibinfo {author} {\bibfnamefont {I.~H.}\ \bibnamefont {Bell}},
  \bibinfo {author} {\bibfnamefont {M.~L.}\ \bibnamefont {Huber}},\ and\
  \bibinfo {author} {\bibfnamefont {M.~O.}\ \bibnamefont {McLinden}},\
  }\bibfield  {title} {\bibinfo {title} {Thermophysical properties of fluid
  systems},\ }in\ \href@noop {} {\emph {\bibinfo {booktitle} {NIST Chemistry
  WebBook, NIST Standard Reference Database Number 69}}},\ \bibinfo {editor}
  {edited by\ \bibinfo {editor} {\bibfnamefont {P.~J.}\ \bibnamefont
  {Linstrom}}\ and\ \bibinfo {editor} {\bibfnamefont {W.~G.}\ \bibnamefont
  {Mallard}}}\ (\bibinfo  {publisher} {National Institute of Standards and
  Technology},\ \bibinfo {address} {Gaithersburg, MD},\ \bibinfo {year}
  {2024})\BibitemShut {NoStop}%
\bibitem [{\citenamefont {Wagner}\ and\ \citenamefont
  {Pru{\ss}}(2002)}]{wagnerIAPWSFormulation19952002a}%
  \BibitemOpen
  \bibfield  {author} {\bibinfo {author} {\bibfnamefont {W.}~\bibnamefont
  {Wagner}}\ and\ \bibinfo {author} {\bibfnamefont {A.}~\bibnamefont
  {Pru{\ss}}},\ }\bibfield  {title} {\bibinfo {title} {The {{IAPWS
  Formulation}} 1995 for the {{Thermodynamic Properties}} of {{Ordinary Water
  Substance}} for {{General}} and {{Scientific Use}}},\ }\href
  {https://doi.org/10.1063/1.1461829} {\bibfield  {journal} {\bibinfo
  {journal} {J. Phys. Chem. Ref. Data.}\ }\textbf {\bibinfo {volume} {31}},\
  \bibinfo {pages} {387} (\bibinfo {year} {2002})}\BibitemShut {NoStop}%
\bibitem [{\citenamefont {Vega}\ \emph {et~al.}(2006)\citenamefont {Vega},
  \citenamefont {Abascal},\ and\ \citenamefont {Nezbeda}}]{vega2006}%
  \BibitemOpen
  \bibfield  {author} {\bibinfo {author} {\bibfnamefont {C.}~\bibnamefont
  {Vega}}, \bibinfo {author} {\bibfnamefont {J.~L.~F.}\ \bibnamefont
  {Abascal}},\ and\ \bibinfo {author} {\bibfnamefont {I.}~\bibnamefont
  {Nezbeda}},\ }\bibfield  {title} {\bibinfo {title} {Vapor-liquid equilibria
  from the triple point up to the critical point for the new generation of
  {TIP4P}-like models: {TIP4P/Ew}, {TIP4P/2005}, and {TIP4P/ice}},\ }\href
  {https://doi.org/10.1063/1.2215612} {\bibfield  {journal} {\bibinfo
  {journal} {J. Chem. Phys.}\ }\textbf {\bibinfo {volume} {125}},\ \bibinfo
  {pages} {034503} (\bibinfo {year} {2006})}\BibitemShut {NoStop}%
\bibitem [{\citenamefont {Kawasaki}(1970)}]{kawasaki1970}%
  \BibitemOpen
  \bibfield  {author} {\bibinfo {author} {\bibfnamefont {K.}~\bibnamefont
  {Kawasaki}},\ }\bibfield  {title} {\bibinfo {title} {Kinetic equations and
  time correlation functions of critical fluctuations},\ }\href
  {https://doi.org/https://doi.org/10.1016/0003-4916(70)90375-1} {\bibfield
  {journal} {\bibinfo  {journal} {Ann. Phys.}\ }\textbf {\bibinfo {volume}
  {61}},\ \bibinfo {pages} {1} (\bibinfo {year} {1970})}\BibitemShut {NoStop}%
\bibitem [{\citenamefont {Hohenberg}\ and\ \citenamefont
  {Halperin}(1977)}]{hohenberg1977}%
  \BibitemOpen
  \bibfield  {author} {\bibinfo {author} {\bibfnamefont {P.~C.}\ \bibnamefont
  {Hohenberg}}\ and\ \bibinfo {author} {\bibfnamefont {B.~I.}\ \bibnamefont
  {Halperin}},\ }\bibfield  {title} {\bibinfo {title} {Theory of dynamic
  critical phenomena},\ }\href {https://doi.org/10.1103/RevModPhys.49.435}
  {\bibfield  {journal} {\bibinfo  {journal} {Rev. Mod. Phys.}\ }\textbf
  {\bibinfo {volume} {49}},\ \bibinfo {pages} {435} (\bibinfo {year}
  {1977})}\BibitemShut {NoStop}%
\bibitem [{\citenamefont {Sengers}(1985)}]{sengers1985}%
  \BibitemOpen
  \bibfield  {author} {\bibinfo {author} {\bibfnamefont {J.~V.}\ \bibnamefont
  {Sengers}},\ }\bibfield  {title} {\bibinfo {title} {Transport properties of
  fluids near critical points},\ }\href {https://doi.org/10.1007/BF00522145}
  {\bibfield  {journal} {\bibinfo  {journal} {Int. J. Thermophys.}\ }\textbf
  {\bibinfo {volume} {6}},\ \bibinfo {pages} {203} (\bibinfo {year}
  {1985})}\BibitemShut {NoStop}%
\bibitem [{\citenamefont {Hao}\ \emph {et~al.}(2005)\citenamefont {Hao},
  \citenamefont {Ferrell},\ and\ \citenamefont
  {Bhattacharjee}}]{hao2005critical}%
  \BibitemOpen
  \bibfield  {author} {\bibinfo {author} {\bibfnamefont {H.}~\bibnamefont
  {Hao}}, \bibinfo {author} {\bibfnamefont {R.~A.}\ \bibnamefont {Ferrell}},\
  and\ \bibinfo {author} {\bibfnamefont {J.~K.}\ \bibnamefont
  {Bhattacharjee}},\ }\bibfield  {title} {\bibinfo {title} {Critical viscosity
  exponent for classical fluids},\ }\href@noop {} {\bibfield  {journal}
  {\bibinfo  {journal} {Phys. Rev. E}\ }\textbf {\bibinfo {volume} {71}},\
  \bibinfo {pages} {021201} (\bibinfo {year} {2005})}\BibitemShut {NoStop}%
\bibitem [{\citenamefont {Barmatz}\ \emph {et~al.}(2007)\citenamefont
  {Barmatz}, \citenamefont {Hahn}, \citenamefont {Lipa},\ and\ \citenamefont
  {Duncan}}]{barmatz2007}%
  \BibitemOpen
  \bibfield  {author} {\bibinfo {author} {\bibfnamefont {M.}~\bibnamefont
  {Barmatz}}, \bibinfo {author} {\bibfnamefont {I.}~\bibnamefont {Hahn}},
  \bibinfo {author} {\bibfnamefont {J.~A.}\ \bibnamefont {Lipa}},\ and\
  \bibinfo {author} {\bibfnamefont {R.~V.}\ \bibnamefont {Duncan}},\ }\bibfield
   {title} {\bibinfo {title} {Critical phenomena in microgravity: Past,
  present, and future},\ }\href {https://doi.org/10.1103/RevModPhys.79.1}
  {\bibfield  {journal} {\bibinfo  {journal} {Rev. Mod. Phys.}\ }\textbf
  {\bibinfo {volume} {79}},\ \bibinfo {pages} {1} (\bibinfo {year}
  {2007})}\BibitemShut {NoStop}%
\bibitem [{\citenamefont {Fisher}\ and\ \citenamefont
  {Barber}(1972)}]{fisher1972}%
  \BibitemOpen
  \bibfield  {author} {\bibinfo {author} {\bibfnamefont {M.~E.}\ \bibnamefont
  {Fisher}}\ and\ \bibinfo {author} {\bibfnamefont {M.~N.}\ \bibnamefont
  {Barber}},\ }\bibfield  {title} {\bibinfo {title} {Scaling theory for
  finite-size effects in the critical region},\ }\href
  {https://doi.org/10.1103/PhysRevLett.28.1516} {\bibfield  {journal} {\bibinfo
   {journal} {Phys. Rev. Lett.}\ }\textbf {\bibinfo {volume} {28}},\ \bibinfo
  {pages} {1516} (\bibinfo {year} {1972})}\BibitemShut {NoStop}%
\bibitem [{\citenamefont {Wilding}\ and\ \citenamefont
  {Binder}(1996)}]{wilding1996}%
  \BibitemOpen
  \bibfield  {author} {\bibinfo {author} {\bibfnamefont {N.}~\bibnamefont
  {Wilding}}\ and\ \bibinfo {author} {\bibfnamefont {K.}~\bibnamefont
  {Binder}},\ }\bibfield  {title} {\bibinfo {title} {Finite-size scaling for
  near-critical continuum fluids at constant pressure},\ }\href
  {https://doi.org/https://doi.org/10.1016/0378-4371(96)00213-0} {\bibfield
  {journal} {\bibinfo  {journal} {Phys. A: Stat. Mech. Appl.}\ }\textbf
  {\bibinfo {volume} {231}},\ \bibinfo {pages} {439} (\bibinfo {year}
  {1996})}\BibitemShut {NoStop}%
\bibitem [{\citenamefont {Qian}\ \emph {et~al.}(2026)\citenamefont {Qian},
  \citenamefont {Deng}, \citenamefont {Shchur},\ and\ \citenamefont
  {Bl{\"o}te}}]{qian2026ising}%
  \BibitemOpen
  \bibfield  {author} {\bibinfo {author} {\bibfnamefont {X.}~\bibnamefont
  {Qian}}, \bibinfo {author} {\bibfnamefont {Y.}~\bibnamefont {Deng}}, \bibinfo
  {author} {\bibfnamefont {L.~N.}\ \bibnamefont {Shchur}},\ and\ \bibinfo
  {author} {\bibfnamefont {H.~W.}\ \bibnamefont {Bl{\"o}te}},\ }\bibfield
  {title} {\bibinfo {title} {Ising models on the hydrogen peroxide and other
  lattices},\ }\href@noop {} {\bibfield  {journal} {\bibinfo  {journal} {Phys.
  A: Stat. Mech. Appl.}\ ,\ \bibinfo {pages} {131679}} (\bibinfo {year}
  {2026})}\BibitemShut {NoStop}%
\bibitem [{\citenamefont {Sun}\ \emph {et~al.}(2021)\citenamefont {Sun},
  \citenamefont {Hastings}, \citenamefont {Ishikawa}, \citenamefont {Baron},\
  and\ \citenamefont {Monaco}}]{sun2021}%
  \BibitemOpen
  \bibfield  {author} {\bibinfo {author} {\bibfnamefont {P.}~\bibnamefont
  {Sun}}, \bibinfo {author} {\bibfnamefont {J.~B.}\ \bibnamefont {Hastings}},
  \bibinfo {author} {\bibfnamefont {D.}~\bibnamefont {Ishikawa}}, \bibinfo
  {author} {\bibfnamefont {A.~Q.~R.}\ \bibnamefont {Baron}},\ and\ \bibinfo
  {author} {\bibfnamefont {G.}~\bibnamefont {Monaco}},\ }\bibfield  {title}
  {\bibinfo {title} {Universal two-component dynamics in supercritical
  fluids},\ }\href {https://doi.org/10.1021/acs.jpcb.1c07900} {\bibfield
  {journal} {\bibinfo  {journal} {J. Phys. Chem. B}\ }\textbf {\bibinfo
  {volume} {125}},\ \bibinfo {pages} {13494} (\bibinfo {year}
  {2021})}\BibitemShut {NoStop}%
\bibitem [{\citenamefont {Ranieri}\ \emph {et~al.}(2021)\citenamefont
  {Ranieri}, \citenamefont {Klotz}, \citenamefont {Gaal}, \citenamefont
  {Koza},\ and\ \citenamefont {Bove}}]{ranieri2021diffusion}%
  \BibitemOpen
  \bibfield  {author} {\bibinfo {author} {\bibfnamefont {U.}~\bibnamefont
  {Ranieri}}, \bibinfo {author} {\bibfnamefont {S.}~\bibnamefont {Klotz}},
  \bibinfo {author} {\bibfnamefont {R.}~\bibnamefont {Gaal}}, \bibinfo {author}
  {\bibfnamefont {M.~M.}\ \bibnamefont {Koza}},\ and\ \bibinfo {author}
  {\bibfnamefont {L.~E.}\ \bibnamefont {Bove}},\ }\bibfield  {title} {\bibinfo
  {title} {Diffusion in dense supercritical methane from quasi-elastic neutron
  scattering measurements},\ }\href@noop {} {\bibfield  {journal} {\bibinfo
  {journal} {Nat. Commun.}\ }\textbf {\bibinfo {volume} {12}},\ \bibinfo
  {pages} {1958} (\bibinfo {year} {2021})}\BibitemShut {NoStop}%
\end{thebibliography}%

\end{document}